\documentclass[aps,prd,twocolumn,superscriptaddress,longbibliography,nofootinbib,10pt]{revtex4-2}
\usepackage{graphicx}
\usepackage[hidelinks]{hyperref}
\usepackage{amsmath}
\usepackage{amssymb}
\usepackage[dvipsnames]{xcolor}
\usepackage{orcidlink}
\usepackage{xspace}

\graphicspath{{figures/}}
\usepackage{comment}
\usepackage[normalem]{ulem}

\newcommand{\Mpl}{M_{\rm pl}}

\begin{document}

\title{On the Stability of Oscillons in the Presence of Direct Couplings}

\author{J'sun Gardner\,\orcidlink{0009-0001-7764-546X}}
\email{jgard1114@gmail.com}
\affiliation{Department of Physics, Kenyon College, Gambier, Ohio 43022, U.S.A.}

\author{John T. Giblin, Jr.\,\orcidlink{0000-0003-1505-8670}}
\email{giblinj@kenyon.edu}
\affiliation{Department of Physics, Kenyon College, Gambier, Ohio 43022, U.S.A.}
\affiliation{CERCA/ISO, Department of Physics, Case Western Reserve University, Cleveland, Ohio 44106, U.S.A.}
\affiliation{Center for Cosmology and AstroParticle Physics (CCAPP) and Department of Physics, The Ohio State University, Columbus, Ohio 43210, U.S.A.}

\author{Islam Khan\,\orcidlink{0000-0001-8836-3604}}
\email{rrb8bs@uvawise.edu}
\affiliation{Department of Natural Sciences, University of Virginia's College at Wise, Wise, Virginia, 24293, U.S.A.}

\author{Peter Krosniak\,\orcidlink{0000-0002-2544-915X}}
\email{krosniak1@kenyon.edu}
\affiliation{Department of Physics, Kenyon College, Gambier, Ohio 43022, U.S.A.}

\begin{abstract}
Oscillons are long-lived, localized, non-topological structures that can form in scalar fields with certain couplings.  Oscillons can form copiously at the end of inflation in $\alpha$-attractor models.  Since they gravitate like matter, whether and how quickly they decay when the inflaton is coupled to other fields determines how long it takes the Universe to become radiation dominated.  Recent lattice simulations of an inflaton coupled to a light scalar through a four-leg interaction, $g^2\phi^2\chi^2/2$, predict that oscillon lifetimes fall as an approximate power law in $g^2$.  We repeat these simulations for the E-model to look for numerical convergence of this result.  At the resolution used in previous work we reproduce the reported lifetimes, but when the lattice spacing is halved, the half-life of the oscillon population changes at every coupling we consider, typically by factors of two to four, and at the weakest couplings oscillons that decay at the lower resolution survive until the end of the simulation, indistinguishable from uncoupled oscillons.  The formation of oscillons, on the other hand, is robust.  We suggest that this is because oscillons, which have a fixed physical size, shrink through the comoving lattice spacing as the Universe expands, after which energy is transferred to the coupled field.  Statements about the coupling dependence of oscillon decay therefore require explicit proof that the quantitative decay lifetimes are independent of the numerical parameters.
\end{abstract}

\maketitle

\section{Introduction}

While inflation successfully resolves the most perplexing issues of standard big-bang cosmology \cite{Starobinsky:1980te,Guth:1980zm,Linde:1981mu,Albrecht:1982wi,Linde:1983gd}, and seeds the perturbations we observe in the cosmic microwave background \cite{Mukhanov:1981xt,Hawking:1982cz,Starobinsky:1982ee,Guth:1982ec,Bardeen:1983qw,Planck:2018vyg,Planck:2018jri}, it tends to leave the Universe cold, devoid of particles with momentum, and ill-prepared for the onset of big-bang nucleosynthesis.  Understanding how the Universe transferred the energy trapped in the homogeneous mode of the inflaton into other degrees of freedom, a period known as {\sl reheating} \cite{Albrecht:1982mp,Turner:1983he,Kolb:1990vq}, is one of the less understood periods of cosmic history (see Refs.~\cite{Bassett:2005xm,Allahverdi:2010xz,Amin:2014eta,Lozanov:2019jxc} for reviews).

Often, the models we use to realize inflation, and the couplings between these models and other degrees of freedom, end up exhibiting non-linear dynamics that lead to the decay of the inflaton condensate via parametric \cite{Traschen:1990sw,Kofman:1994rk,Shtanov:1994ce,Kofman:1996mv,Kofman:1997yn,Greene:1997fu} or tachyonic \cite{Felder:2000hj,Felder:2001kt} instabilities.  These instabilities allow for efficient decay of the homogeneous mode of the inflaton, kick-starting the process of reheating--hence named {\sl pre}heating.  The excitation of non-zero modes of the fields very frequently leads to a radiation-dominated Universe, leaving the nonlinear interactions the final job of thermalizing the resulting radiative bath.  Since these dynamics are non-linear, they are most often studied with lattice simulations \cite{Felder:2000hq,Felder:2006cc,Frolov:2008hy,Child:2012qg,Figueroa:2020rrl,Figueroa:2021yhd}, which have now been applied to a wide range of models and couplings \cite{Amin:2010jq,Amin:2010dc,Amin:2011hj,Amin:2013ika,Lozanov:2014zfa,Antusch:2015ziz,Antusch:2015vna,DeCross:2015uza,DeCross:2016fdz,DeCross:2016cbs,Kim:2017duj,Lozanov:2017hjm,Musoke:2019ima,Niemeyer:2019gab,Nguyen:2019kbm,Martin:2019nuw,Figueroa:2020rrl,Eggemeier:2020zeg,Iarygina:2020dwe,Sang:2020kpd,Martin:2020fgl,vandeVis:2020qcp,Kost:2021rbi,Garcia:2021iag,Cyncynates:2021rtf,Eggemeier:2021smj,Kim:2021ipz,Figueroa:2022iho,Joana:2022uwc,Cyncynates:2022wlq,Mahbub:2023faw,Piani:2023aof,Shafi:2024jig,Sui:2024grm,Jia:2024fmo,Piani:2025dpy,Baeza-Ballesteros:2025tme,Li:2025ioq,del-Corral:2025fzz,Martinez:2025ana,Gu:2026ajw,Lozanov:2026dgu,Laverda:2026slq}.

For some inflationary models, particularly those with slightly negative four-leg self-interactions, the dynamics of this period can lead to the formation of local, non-topological, compact structures known as {\sl oscillons} \cite{Bogolyubsky:1976nx,Bogolyubsky:1976sc,Gleiser:1993pt,Copeland:1995fq,Adib:2002ff,Kasuya:2002zs,Farhi:2005rz,Saffin:2006yk,Fodor:2008du,Amin:2010xe,Amin:2010dc,Amin:2010jq,Hertzberg:2010yz,Amin:2011hj,Salmi:2012ta,Zhou:2013tsa,Lozanov:2014zfa,Antusch:2017vga,Kim:2017duj,Amin:2018xfe,Sang:2019ndv,Gleiser:2019rvw,Ibe:2019vyo,Antusch:2019qrr,Zhang:2020bec,Kim:2021ipz,vanDissel:2023zva} (see Ref.~\cite{Zhou:2024mea} for a recent review).  In the $\alpha$-attractor models \cite{Kallosh:2013yoa,Kallosh:2013maa,Kallosh:2014rga,Kallosh:2016gqp} favored by observations of the cosmic microwave background \cite{Planck:2018jri,BICEP:2021xfz,Mishra:2022ijb} (though see Refs.~\cite{AtacamaCosmologyTelescope:2025blo,AtacamaCosmologyTelescope:2025nti,SPT-3G:2025bzu} for recent tension), self-resonance after inflation produces oscillons that can, for a time, carry a significant fraction of the energy density of the Universe \cite{Lozanov:2016hid,Lozanov:2017hjm,Lozanov:2019ylm,Mahbub:2023faw,Garcia:2023dyf,Shafi:2024jig}.  Since oscillons are massive, compact, and long-lived, a Universe full of them behaves like a pressureless fluid, and so their formation can delay the transition to radiation domination \cite{Lozanov:2016hid,Lozanov:2017hjm}.  Oscillons are also of interest in their own right: they may seed primordial black holes \cite{Cotner:2018vug,Cotner:2019ykd,Widdicombe:2019woy,Nazari:2020fmk,Aurrekoetxea:2023jwd,Adshead:2025gka}, and, along with preheating more generally, they source a stochastic background of gravitational waves \cite{Khlebnikov:1997di,Easther:2006gt,Easther:2006vd,Easther:2007vj,Garcia-Bellido:2007nns,Dufaux:2007pt,Antusch:2016con,Liu:2017hua,Amin:2018xfe,Helfer:2018vtq,Hiramatsu:2020obh}.  Their formation and evolution have been studied including gravitational backreaction, both in the Newtonian limit \cite{Lozanov:2019ylm,Amin:2019ums} and in full general relativity \cite{Easther:1999ws,Finelli:2000gi,Bastero-Gil:2007lsx,Bastero-Gil:2010tpb,Bastero-Gil:2011jyw,Kou:2019bbc,Giblin:2019nuv,Kou:2021bij,Aurrekoetxea:2023jwd,Adshead:2023mvt} (see Ref.~\cite{Aurrekoetxea:2024ypv} for a review of numerical relativity in cosmology), and most recently in modified theories of gravity \cite{Waeming:2026wrp}.

The obvious question, then, is what happens to oscillons when the inflaton is coupled to other fields -- which, after all, it must be if the Universe is to reheat.  The authors of Ref.~\cite{Shafi:2024jig} recently addressed this question by coupling the inflaton in both the E- and T-model $\alpha$-attractors to a light scalar via a four-leg interaction and simulating the resulting dynamics on a $128^3$ lattice.  While there are several analytic and numerical claims in that work, one primary result derives from lattice simulations that examine the decay of oscillons.  They found that robust oscillons form for $g^2\lesssim10^{-4}$, that sufficiently large couplings, $g^2\gtrsim4\times10^{-5}$, disrupt their formation, and that in between, oscillon lifetimes fall with the coupling, approximately as $\tau_{\rm osc}\propto(g^2)^{-1.1}$ for the E-model.  Their simulations were performed at a single resolution, and the oscillon lifetime they report is of order $10^3\,{\rm m^{-1}}$ even in the absence of a coupling.  This is a sharp and potentially very useful statement about the post-inflationary Universe.

In this paper we ask whether the {\sl decay} of oscillons in this scenario is a robust feature of the simulations.  To make a direct comparison with previous work, we repeat the E-model simulations of Ref.~\cite{Shafi:2024jig}, with the same couplings, using an independent code, {\sc GABE} \cite{Child:2012qg,Giblin:2019nuv}, at two resolutions.  At the lower of our two resolutions we reproduce the lifetimes of Ref.~\cite{Shafi:2024jig}; at the higher, the half-life of the oscillon population diverges from those found in~\cite{Shafi:2024jig} at every coupling, and at the weakest couplings oscillons no longer decay before the end of the simulation.  We suggest that this is due to the fact that oscillons, which have a fixed physical size, shrink through the comoving lattice spacing as the Universe expands -- an effect noted, but not quantified, in Ref.~\cite{Shafi:2024jig}.  We focus on the E-model, where Ref.~\cite{Shafi:2024jig} found the strongest dependence of the lifetime on the coupling; we expect the same considerations to apply to the T-model.

\section{Model and Simulations}
\label{sec:model}

We adopt the model in Ref.~\cite{Shafi:2024jig}, so that we can make direct comparison to previous work; however, we have historically found that any oscillon-producing inflationary scenario carries the same challenge.  In this model, there is an inflaton, $\phi$, and a coupled decay field, $\chi$,
\begin{equation}
    \label{eq:model}
    \mathcal{L} = -\frac{1}{2}\partial_\mu \phi \partial^\mu \phi - \frac{1}{2}\partial_\mu \chi \partial^\mu \chi - V(\phi) - \frac{g^2}{2}\phi^2\chi^2.
\end{equation}
The inflaton is subject to the E-model $\alpha$-attractor potential,
\begin{equation}
    \label{eq:Potential-E}
   V(\phi)=V_0 \left(1-e^{-\lambda\phi/\Mpl} \right)^2 ,
\end{equation}
where $\Mpl$ is the reduced Planck mass, $\Mpl = (8\pi G)^{-1/2}$.  The potential is quadratic near its minimum, with mass $m^2=2\lambda^2V_0/\Mpl^2$, but flattens after $\phi\gtrsim \Mpl/\lambda$; it is this flattening, and the slightly negative self-coupling it creates near the minimum, that allows for the formation of oscillons.  As in Ref.~\cite{Shafi:2024jig}, we take $\lambda=50\sqrt{2/3}$ and $V_0=4.8\times10^{-13}\Mpl^4$, so that $m=4.0\times10^{-5}\Mpl$, and consider the same nine couplings, $0\le g^2\le4\times10^{-5}$.  Both fields are minimally coupled to a flat Friedmann-Lema\^itre-Robertson-Walker spacetime using cosmic time,
\begin{align}
    \label{eq:eomphi}
    \ddot{\phi} + 3H\dot{\phi} - \frac{\nabla^{2}\phi }{a^{2}} + V'(\phi) + g^2\chi^2\phi &= 0,\\
    \label{eq:eomchi}
    \ddot{\chi} + 3H\dot{\chi} - \frac{\nabla^{2}\chi }{a^{2}} + g^2\phi^2\chi &= 0,
\end{align}
where the Hubble parameter, $H\equiv\dot a/a$, is determined by the spatially averaged energy density on the lattice.

We solve Eqs.~(\ref{eq:eomphi}) and (\ref{eq:eomchi}) with {\sc GABE} \cite{Child:2012qg}, with second-order finite differencing spatial stencils and a second-order Runge-Kutta (RK2) integrator in time, with $\Delta t=\Delta x/30$.  We perform every simulation on both $N^3=128^3$ and $256^3$ lattices of comoving side $L=40\pi e^{-0.3}\,{\rm m^{-1}}\approx93\,{\rm m^{-1}}$, so that $\Delta x\approx0.73\,{\rm m^{-1}}$ and $0.36\,{\rm m^{-1}}$, and evolve until $t=2500\,{\rm m^{-1}}$, by which time the scale factor has grown by a factor of $13$--$16$.

Ref.~\cite{Shafi:2024jig} begins its simulations at the end of inflation, $\phi_{\rm in}=0.038\,\Mpl$ and $\dot\phi_{\rm in}=-5.49\times10^{-7}\Mpl^2$, in a box of side $L=40\pi\,{\rm m^{-1}}$.  At that point, the first few oscillations of the inflaton are tachyonic, and {\sc GABE} does not permit the initialization of tachyonic modes\footnote{Other numerical packages allow for the initialization of tachyonic modes by setting those modes to zero (e.g.\ {\sc LatticeEasy}).}.  We therefore begin slightly earlier, at $\phi_0=0.141\,\Mpl$ and $\dot\phi_0=-4.80\times10^{-8}\Mpl^2$, while all modes are still massive.  Our homogeneous background passes through $(\phi_{\rm in},\dot\phi_{\rm in})$ at $t\approx30\,{\rm m^{-1}}$, after exactly $0.30$ $e$-folds of expansion, and so we shrink our box by $e^{-0.3}$; therefore our lattices have the same comoving size as that of Ref.~\cite{Shafi:2024jig}, and our $N=128$ simulations have the same resolution.  We add vacuum fluctuations to both fields with the spectrum $|\delta f_k|^2=1/(2\omega_k)$.  Simulations at the two resolutions share a random seed but, since the lattices differ, are different realizations of the initial conditions.

\section{Figures of Merit}
\label{sec:fom}

We identify oscillons as regions of high energy density, and define the fraction of the total energy contained in regions with more than $n$ times the mean energy density, $\bar\rho$,
\begin{equation}
    \label{eq:fn}
    f_n(t) = \frac{1}{N^3}\sum_{\rho > n\bar\rho}\frac{\rho(t,\vec x)}{\bar{\rho}}.
\end{equation}
As our primary indicator, we take $n=4$; the lower threshold $n=2$ is contaminated at late times by ordinary fluctuations of the radiation-like $\chi$, while $n=6$ gives nearly the same results as $n=4$.  From $f_4(t)$ we define the {\sl formation time}, $t_{\rm form}$, when $f_4$ first reaches half of its maximum, $f_4^{\rm max}$; and the {\sl half-life}, $t_{1/2}$, when $f_4$ falls back below $f_4^{\rm max}/2$.  Since oscillons can deposit their energy in $\chi$, we also track the fraction of the energy in the kinetic and gradient energy of the decay field, \begin{equation}
\varepsilon_\chi \equiv \frac{1}{2}\dot{\chi}^2 + \frac{1}{2a^2}\left(\nabla \chi\right)^2.
\end{equation}

To compare directly with Ref.~\cite{Shafi:2024jig}, we also compute the oscillon lifetime as they define it: the duration of the phase in which the gradient energy of the inflaton,
\begin{equation}
G_\phi \equiv \frac{1}{2} \left(\nabla \phi\right)^2,
\end{equation}
scales like non-relativistic matter, $G_\phi\propto a^{-3}$, which begins when oscillons form.  We measure the local logarithmic slope of $G_\phi a^3$ with respect to $a$ by fitting over a sliding window of $\Delta t\approx100\,{\rm m^{-1}}$, and take $\tau_{\rm osc}$ to be the length of the first stretch after fragmentation during which the slope stays above $-1/2$.  This estimator depends somewhat on the window, since short-lived dips in $G_\phi a^3$ can end the matter-like phase prematurely; we estimate this uncertainty by varying the window between $\Delta t\approx70$ and $150\,{\rm m^{-1}}$ and the slope threshold between $-1/2$ and $-1$.

Finally, since oscillons have a fixed {\sl physical} size, they shrink in comoving coordinates as $1/a$ while the lattice spacing stays fixed.  We track this with the comoving wavenumber at which the inflaton power spectrum peaks, $k_{\rm peak}(t)$, which, once oscillons have formed, is set by their size.  When $k_{\rm peak}$ reaches the (1-D) Nyquist wavenumber of the lattice, $k_{\rm Nyq}=\pi N/L$, oscillons are resolved by only two points per wavelength.

\section{Results}
\label{sec:results}

\begin{figure}
    \centering
    \includegraphics[width=\columnwidth]{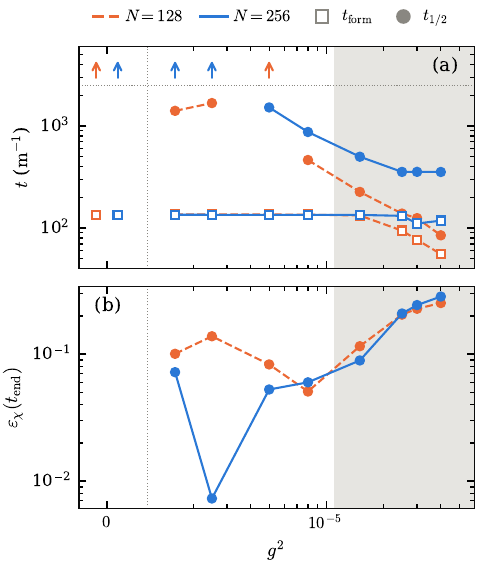}
    \caption{Formation and decay of oscillons as a function of the coupling, for $N=128$ (dashed, orange) and $N=256$ (solid, blue); the uncoupled case is shown at the left of panel (a).  (a) The formation time, $t_{\rm form}$ (open squares), and half-life, $t_{1/2}$ (filled circles), of the oscillon population, defined from $f_4$; arrows denote populations that do not halve before the end of the simulation (dotted line).  Formation is converged for $g^2\lesssim10^{-5}$, but the half-life is not, at any coupling.  (b) The fraction of the energy in $\chi$ at $t=2500\,{\rm m^{-1}}$. The grey shaded region represents coupling strengths for which we are not convinced oscillon formation has converged.}
    \label{fig:fom}
\end{figure}

Our central result is shown in Fig.~\ref{fig:fom}(a): over the range of couplings where oscillon formation has converged, their decay has not.  At the two weakest couplings, $g^2=1.6\times10^{-6}$ and $2.5\times10^{-6}$, the oscillons in our $N=128$ simulations decay, with half-lives of $t_{1/2}\approx1400$ and $1700\,{\rm m^{-1}}$, depositing $10$--$15\%$ of the total energy into $\chi$, as shown in Fig.~\ref{fig:fom}(b).  At $N=256$, however, neither population halves before the end of the simulation, and at $g^2=2.5\times10^{-6}$ the energy in $\chi$ is smaller by a factor of twenty; in fact, for $t\lesssim1500\,{\rm m^{-1}}$ the $N=256$ oscillon populations at these couplings are indistinguishable from the uncoupled one.  At $g^2=5\times10^{-6}$ the discrepancy runs the other way: the $N=256$ population halves at $t_{1/2}\approx1500\,{\rm m^{-1}}$, while the $N=128$ population levels off at about $60\%$ of its peak.  The same plateau appears in the uncoupled $N=128$ simulation, in which the oscillon fraction stops decreasing and begins to grow after $t\approx1200\,{\rm m^{-1}}$, which cannot have anything to do with $\chi$.  At larger couplings, both resolutions agree that oscillons cease to exist in our simulations, but $t_{1/2}$ differs by factors of two to four, as summarized in Table~\ref{tab:fom}.  
\begin{figure*}
    \centering
    \includegraphics[width=\textwidth]{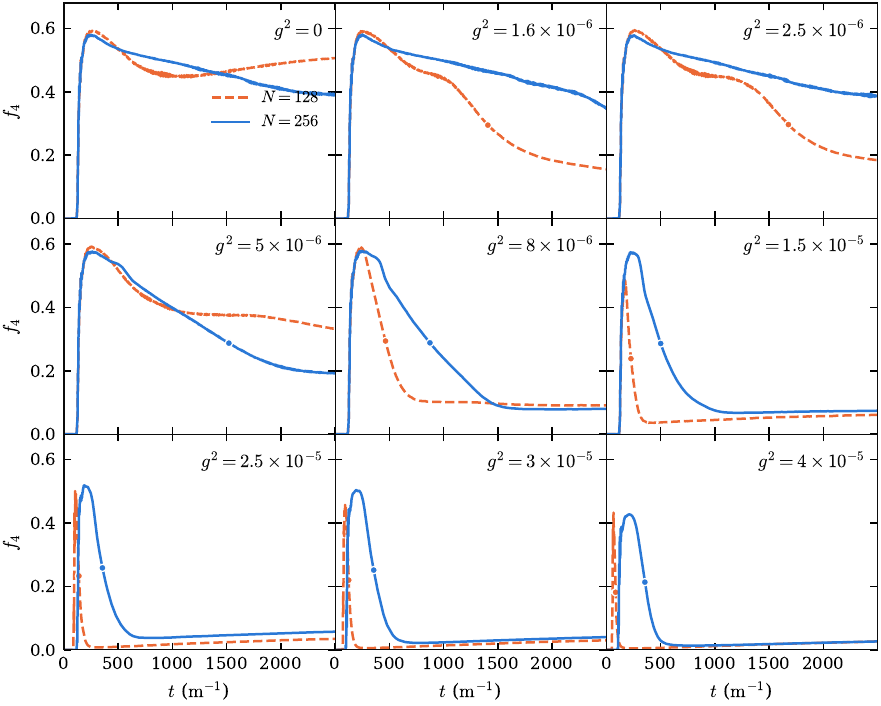}
    \caption{Fraction of the total energy contained in regions with $\rho>4\bar\rho$, $f_4$, for each coupling.  Dashed (orange) curves are simulations with $N=128$ and solid (blue) curves are simulations with $N=256$.  Dots mark the half-life, $t_{1/2}$.  Oscillons form at the same time, and with the same abundance, at both resolutions for $g^2\lesssim10^{-5}$; their subsequent decay does not converge.}
    \label{fig:oscfrac}
\end{figure*}

For $g^2\lesssim10^{-5}$, the formation of oscillons is extremely well converged, as shown in Fig.~\ref{fig:oscfrac}.  For all $g^2\le8\times10^{-6}$, oscillons form at $t\approx135\,{\rm m^{-1}}$ at both resolutions, at which point they contain roughly $60\%$ of the energy of the Universe; $t_{\rm form}$ agrees to within one output slice and $f_4^{\rm max}$ to within $2\%$, as listed in Table~\ref{tab:fom}.  For couplings larger than $g^2 \sim 10^{-5}$, we cannot be sure that the simulations have converged for the formation of oscillons, either.  Fig.~\ref{fig:oscfrac} shows that the rise of the oscillon fraction, $f_4$, is not consistent between the two resolutions.  This effect becomes more important when $g^2 \gtrsim 2.5\times 10^{-5}$. For these larger couplings, the peak oscillon fraction falls, which looks consistent with the suppression of oscillon formation found in Ref.~\cite{Shafi:2024jig}.  Nonetheless, we include these runs here for a full comparison with that work.

\begin{table*}
\caption{Figures of merit at both resolutions.  Times are in units of ${\rm m^{-1}}$; $\tau_{\rm osc}$ is defined as in Ref.~\cite{Shafi:2024jig}.}
\label{tab:fom}
\begin{ruledtabular}
\begin{tabular}{c|cc|cc|cc|cc}
 & \multicolumn{2}{c|}{$t_{\rm form}$} & \multicolumn{2}{c|}{$t_{1/2}$} & \multicolumn{2}{c|}{$\tau_{\rm osc}$} & \multicolumn{2}{c}{$\varepsilon_\chi^{\rm end}$} \\
$g^2$ & $128$ & $256$ & $128$ & $256$ & $128$ & $256$ & $128$ & $256$ \\
\hline
0 & 135 & 135 & $>2500$ & $>2500$ & 620 & 2022 & 4.9e-07 & 8.7e-06 \\
$1.6\times10^{-6}$ & 136 & 135 & 1407 & $>2500$ & 610 & 1916 & 1.0e-01 & 7.2e-02 \\
$2.5\times10^{-6}$ & 136 & 135 & 1677 & $>2500$ & 600 & 2008 & 1.4e-01 & 7.3e-03 \\
$5\times10^{-6}$ & 136 & 135 & $>2500$ & 1521 & 509 & 328 & 8.3e-02 & 5.3e-02 \\
$8\times10^{-6}$ & 135 & 135 & 464 & 874 & 109 & 199 & 5.1e-02 & 6.0e-02 \\
$1.5\times10^{-5}$ & 133 & 135 & 226 & 500 & 46 & 99 & 1.2e-01 & 8.9e-02 \\
$2.5\times10^{-5}$ & 94 & 132 & 139 & 355 & 36 & 48 & 2.0e-01 & 2.1e-01 \\
$3\times10^{-5}$ & 77 & 111 & 125 & 356 & 40 & 46 & 2.3e-01 & 2.4e-01 \\
$4\times10^{-5}$ & 56 & 118 & 85 & 354 & 44 & 46 & 2.5e-01 & 2.8e-01 \\

\end{tabular}
\end{ruledtabular}
\end{table*}

\begin{figure}
    \centering
    \includegraphics[width=\columnwidth]{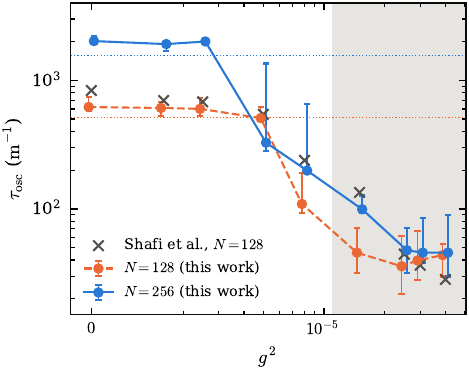}
    \caption{Oscillon lifetime, defined as in Ref.~\cite{Shafi:2024jig} as the duration of the phase in which $G_\phi\propto a^{-3}$, as a function of the coupling.  Crosses are the E-model lifetimes of Ref.~\cite{Shafi:2024jig} (their Table 3); dashed (orange) and solid (blue) curves are our $N=128$ and $N=256$ simulations, with error bars showing the sensitivity to the choices made in our estimator.  Horizontal dotted lines mark the time between oscillon formation and the moment oscillons reach the Nyquist scale of each lattice, Fig.~\ref{fig:kpeak}. The grey shaded region represents coupling strengths for which we are not convinced oscillon formation has converged.}
    \label{fig:tau}
\end{figure}

Fig.~\ref{fig:tau} shows the oscillon lifetime as defined in Ref.~\cite{Shafi:2024jig}.  At $N=128$, we reproduce their E-model lifetimes at both weak and strong coupling: for $g^2\le5\times10^{-6}$ we find $\tau_{\rm osc}\approx500$--$620\,{\rm m^{-1}}$, compared to their $550$--$830 \,{\rm m^{-1}}$, and for $g^2\ge2.5\times10^{-5}$ the matter-like phase lasts only $\Delta t\approx40\,{\rm m^{-1}}$ at both resolutions, as in Ref.~\cite{Shafi:2024jig}.  At $N=256$, however, the lifetimes for $g^2\le2.5\times10^{-6}$ roughly triple, to $\tau_{\rm osc}\approx2000\,{\rm m^{-1}}$, and become independent of the coupling: they are indistinguishable from the uncoupled case.  At both resolutions, the matter-like phase of weakly coupled (and uncoupled) oscillons ends when oscillons reach the Nyquist scale of the lattice.  At intermediate couplings, $g^2=8\times10^{-6}$ and $1.5\times10^{-5}$, our $N=128$ lifetimes are roughly half of those of Ref.~\cite{Shafi:2024jig}; we attribute this to our time integrator, which (see below) spuriously amplifies $\chi$ at $N=128$ once $g\phi\Delta t$ becomes appreciable, and to which the integrator of Ref.~\cite{Shafi:2024jig} is not susceptible.  This estimator is unreliable at $g^2=5\times10^{-6}$ and $N=256$, where the matter-like phase does not end abruptly: the logarithmic slope of $G_\phi a^3$ drifts slowly between $-1/2$ and $-1$ over $700\lesssim t\lesssim1500\,{\rm m^{-1}}$, so that the end of the phase, and hence $\tau_{\rm osc}$, depends strongly on the threshold, as reflected in the large error bar.  The half-life, $t_{1/2}\approx1500\,{\rm m^{-1}}$, suggests that the longer of these lifetimes, $\tau_{\rm osc}\approx1400\,{\rm m^{-1}}$, is the more representative; this is one reason we prefer $t_{1/2}$, which requires no fit, as our primary measure of oscillon decay.  A quick reading of Fig.~\ref{fig:tau} might suggest that, at strong coupling, our simulations have converged and agree with prior work; however, we do not trust this agreement, since other statistics, e.g.\ $f_4$ in Fig.~\ref{fig:oscfrac}, are clearly resolution dependent.

\begin{figure*}
    \centering
    \includegraphics[width=\textwidth]{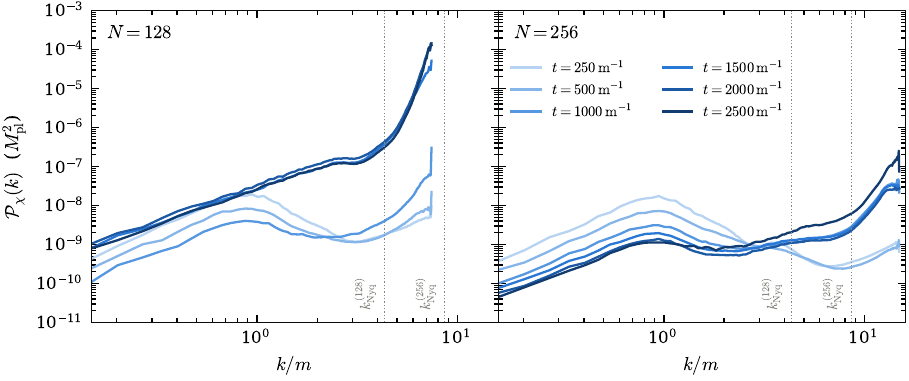}
    \caption{Dimensionless power spectrum of the reheaton, $\mathcal{P}_\chi(k)=k^3P_\chi(k)/2\pi^2$, normalized so that $\langle\chi^2\rangle=\int d\ln k\,\mathcal{P}_\chi(k)$, at several times for $g^2=2.5\times10^{-6}$ at $N=128$ (left) and $N=256$ (right), as a function of comoving wavenumber.  Vertical dotted lines mark the Nyquist wavenumbers of the two lattices.  At $N=128$, the late-time growth of $\chi$ is concentrated at the lattice cutoff.}
    \label{fig:spectra}
\end{figure*}

\begin{figure}
    \centering
    \includegraphics[width=\columnwidth]{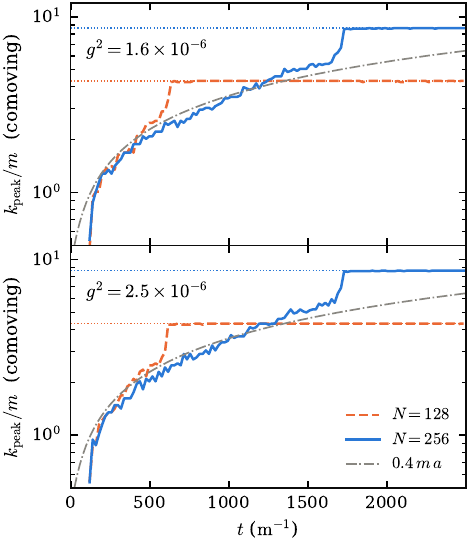}
    \caption{Comoving wavenumber at which the inflaton power spectrum, $k^3P_\phi$, peaks, for the two weakest couplings.  Horizontal dotted lines mark the Nyquist wavenumber of each lattice, and the dot-dashed line shows a fixed physical wavenumber, $k/a=0.4\,m$.}
    \label{fig:kpeak}
\end{figure}

The origin of this disagreement is clear from Figs.~\ref{fig:spectra} and \ref{fig:kpeak}.  At $N=128$ and $g^2=2.5\times10^{-6}$, the power in $\chi$ at the highest wavenumbers on the lattice grows by more than four orders of magnitude between $t=500$ and $1500\,{\rm m^{-1}}$, while modes with $k\lesssim m$ barely change, Fig.~\ref{fig:spectra}.  The same feature appears at $N=256$, but only at the very end of the simulation and only at that lattice's (higher) cutoff.  Physical decay of oscillons into $\chi$ would populate momenta set by the oscillon size and frequency, not by the lattice spacing.

After oscillons form, the peak of the inflaton spectrum grows in proportion to the scale factor, $k_{\rm peak}\approx0.4\,m\,a$, as expected for objects with a fixed physical size, as shown in Fig.~\ref{fig:kpeak}.  It reaches the Nyquist wavenumber at $t\approx650\,{\rm m^{-1}}$ for $N=128$ and at $t\approx1700\,{\rm m^{-1}}$ for $N=256$ -- precisely when the corresponding simulations begin to transfer energy into $\chi$ at the lattice cutoff and the oscillon populations begin to diverge.  Once oscillons are resolved by only a few points, their profiles, and therefore their frequencies and their coupling to $\chi$, are set by the lattice rather than by the continuum equations of motion, and their subsequent decay is not trustworthy.

\begin{figure*}
    \centering
    \includegraphics[width=\textwidth]{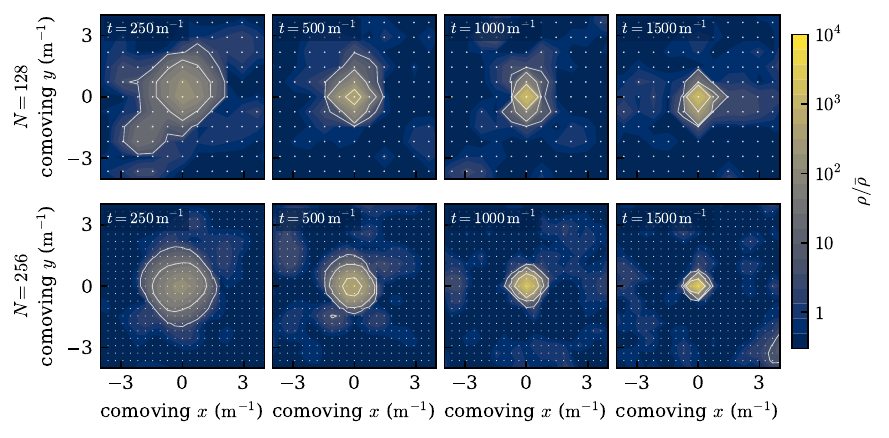}
    \caption{Slices of the energy density, $\rho/\bar\rho$, through the densest lattice site at $t=250$, $500$, $1000$, and $1500\,{\rm m^{-1}}$ for the uncoupled case, $g^2=0$, at $N=128$ (top, $\Delta x=0.73\,{\rm m^{-1}}$) and $N=256$ (bottom, $\Delta x=0.36\,{\rm m^{-1}}$).  Filled contours are logarithmically spaced, white lines mark $\rho/\bar\rho=4$, $30$, and $300$, and white dots mark the lattice sites; the window is the same comoving region, $8\,{\rm m^{-1}}$ on a side, in every panel.  From $t=1000\,{\rm m^{-1}}$ on, the oscillon core is a single lattice site at $N=128$, and its peak density saturates at $\rho/\bar\rho\approx1.5\times10^3$; at $N=256$ the oscillon continues to shrink in comoving units, its peak density reaching $\rho/\bar\rho\approx3\times10^3$ by $t=1500\,{\rm m^{-1}}$.}
    \label{fig:slices0}
\end{figure*}

\begin{figure*}
    \centering
    \includegraphics[width=\textwidth]{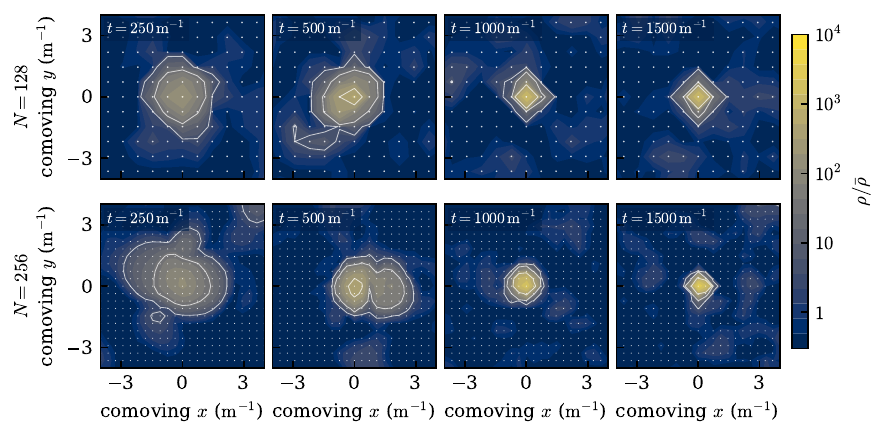}
    \caption{As in Fig.~\ref{fig:slices0}, for $g^2=2.5\times10^{-6}$.}
    \label{fig:slices25}
\end{figure*}

It is also possible to visually see how the discretization of space leads to the inability for our simulations to resolve oscillons after a certain period of time.  Figures~\ref{fig:slices0} and~\ref{fig:slices25} show two-dimensional slices of the energy density through the densest lattice site at four different times, from shortly after formation ($t=250\,{\rm m^{-1}}$) until $t=1500\,{\rm m^{-1}}$, over which the scale factor grows by a factor of $3$.  At $t=250\,{\rm m^{-1}}$ the oscillons are reasonably well resolved at both resolutions: the core -- the region with $\rho$ above half of its peak value -- is two lattice sites across at $N=128$ and three to four at $N=256$.  By $t=500\,{\rm m^{-1}}$ the core is one to two sites across at $N=128$, while at $N=256$ it is still three sites across and the oscillon is recognizably round.  From $t=1000\,{\rm m^{-1}}$ on, the core at $N=128$ is a single lattice site, and the contours simply connect it to its nearest neighbors; the oscillon can shrink no further on this lattice, and its peak density stays at $\rho/\bar\rho\approx1.3$--$1.5\times10^3$.  At $N=256$ the core is down to one or two sites by $t=1000\,{\rm m^{-1}}$, as the oscillons approach the Nyquist scale of the finer lattice, but the oscillon continues to contract in comoving units, and its peak density grows to $\rho/\bar\rho\approx3\times10^3$ by $t=1500\,{\rm m^{-1}}$.  The picture is the same with and without the coupling to $\chi$.

At strong coupling there is a second, purely temporal, effect specific to our integrator.  RK2 is not symplectic, and amplifies an oscillator of frequency $\omega$ by $\sqrt{1+(\omega\Delta t)^4/4}$ per step.  The coupling gives $\chi$ an effective mass $g\phi$, so that on the initial slice $m_\chi\Delta t\approx0.55$ at $N=128$ for $g^2=4\times10^{-5}$, and $\approx0.3$ for $g^2=8\times10^{-6}$--$1.5\times10^{-5}$.  At $N=128$ this spuriously amplifies $\chi$ (by a factor of $\sim10^6$ by $t=40\,{\rm m^{-1}}$ at $g^2=4\times10^{-5}$, in a linearized test, compared to $\sim10$ at $N=256$), and is responsible for the early decay of the condensate, the earlier oscillon formation, and the shorter lifetimes at these couplings.  Because $\Delta t\propto\Delta x$, the effect is suppressed at $N=256$, and the symplectic integrator of Ref.~\cite{Shafi:2024jig} does not suffer from it at all.  It cannot, however, be responsible for the decay of weakly coupled oscillons: at $g=0$ the highest frequency on the lattice satisfies $\omega_{\rm max}\Delta t\lesssim2\sqrt3/30\approx0.1$, decreasing as $1/a$, for which the spurious growth is negligible.

\section{Discussion}
\label{sec:discussion}

Our results show that, in the scenario of Ref.~\cite{Shafi:2024jig}, the {\sl formation} of oscillons is a robust prediction of lattice simulations for $g^2\lesssim10^{-5}$; however, we regret that the {\sl decay} of these structures appears to be a numerical limitation and not a physical effect.  At the resolution used in Ref.~\cite{Shafi:2024jig} -- identical to that of our $N=128$ simulations -- we reproduce their lifetimes, but these lifetimes -- including that of uncoupled oscillons -- coincide with the time at which oscillons shrink below the lattice spacing.  When we halve the lattice spacing, the half-life of the oscillon population changes at every coupling, and at the weakest couplings both the decay and its dependence on $g^2$ disappear.  The power-law dependence of the lifetime on $g^2$ reported in Ref.~\cite{Shafi:2024jig}, at least at weak coupling, seems to be a statement about the lattice rather than about the decay of oscillons.  This is all the more important for simulations that are continued to $t\sim10^4\,{\rm m^{-1}}$, by which time the scale factor has grown by a factor of $\sim40$.  It may well be that oscillons decay physically at these couplings, but on longer timescales than can be captured on a lattice that does not resolve them; either way, the coupling dependence of the lifetime should be revisited with simulations that are converged.  The parametric dependence of oscillon lifetimes is intriguing, but it looks to be a consequence of the parametric dependence of the {\sl numerical} system on $g^2$ and not (yet) a physical one.

Since oscillons have a fixed physical size, any simulation on a fixed comoving lattice will eventually fail to resolve them.  Requiring at least four points per oscillon wavelength until the end of a simulation, $k_{\rm peak}(t_{\rm end})\lesssim k_{\rm Nyq}/2$, gives
\begin{equation}
    N \gtrsim \frac{2 L\, k_{\rm osc}\, a_{\rm end}}{\pi},
\end{equation}
where $k_{\rm osc}\approx0.4\,m$ is the physical oscillon wavenumber.  For our box and $a_{\rm end}\approx16$, this requires $N\gtrsim380$ -- that is, $512^3$ simulations -- or, alternatively, a smaller box or a shorter simulation.

\section{Acknowledgments}
We are particularly indebted to Mustafa Amin, who, along with Hillary Child, recognized the challenges of resolving oscillon decay in lattice simulations during our collaborative work in 2012.  We are also thankful to Mohammed Shafi, Ed Copeland, and Swagat S. Mishra for several important collaborative conversations over the development of this work.

J.G., J.T.G. and P.K. are supported by the National Science Foundation, PHY-2609652, awarded to Kenyon College.  Simulations for this work were carried out on hardware purchased through this award, and previous support from the National Science Foundation and Kenyon College.

\bibliography{osc_decay}

\end{document}